\documentclass[manuscript,nonacm]{acmart}

\AtBeginDocument{}

\usepackage{enumitem}
\usepackage{booktabs}
\usepackage{tabularx}

\usepackage{xcolor}

\usepackage{cleveref} 

\begin{document}

\title{Plotscape: An Authoring Environment for Forming and Maintaining Logic in Branching Narratives}

\author{Zhenglei Liu}
\affiliation{\department{Department of Computer Science and Engineering}
  \institution{Southern University of Science and Technology}
  \city{Shenzhen}
  \state{Guangdong}
  \country{China}
}
\email{12542024@mail.sustech.edu.cn}

\author{Jiaping Li}
\affiliation{\department{Department of Computer Science and Engineering}
  \institution{Southern University of Science and Technology}
  \city{Shenzhen}
  \state{Guangdong}
  \country{China}
}
\email{lijp2024@mail.sustech.edu.cn}

\author{Huanchen Wang}
\affiliation{\department{Department of Computer Science and Engineering}
  \institution{Southern University of Science and Technology}
  \city{Shenzhen}
  \state{Guangdong}
  \country{China}
}
\email{wanghc2022@mail.sustech.edu.cn}
\affiliation{\department{Department of Computer Science}
  \institution{City University of Hong Kong}
  \city{Hong Kong}
  \country{China}
}
\email{hc.wang@my.cityu.edu.hk}

\author{Ruqi Sun}
\affiliation{\department{Department of Computer Science and Engineering}
  \institution{Southern University of Science and Technology}
  \city{Shenzhen}
  \state{Guangdong}
  \country{China}
}
\email{sunrq2024@mail.sustech.edu.cn}

\author{Wenjia Hua}
\affiliation{\department{Department of Computer Science and Engineering}
  \institution{Southern University of Science and Technology}
  \city{Shenzhen}
  \state{Guangdong}
  \country{China}
}
\email{huawj2023@mail.sustech.edu.cn}

\author{Yuxin Ma}
\affiliation{\department{Department of Computer Science and Engineering}
  \institution{Southern University of Science and Technology}
  \city{Shenzhen}
  \state{Guangdong}
  \country{China}
}
\email{mayx@sustech.edu.cn}

\renewcommand{\shortauthors}{Liu et al.}

\begin{abstract}
Authors of branching narratives write content and encode, through variables and conditions, how choices shape later plots. As stories grow, these cross-path effects become hard to track. Existing tools support expressing such logic but offer little help forming it as intentions evolve. A formative study with seven experienced creators showed that authors often decide what an event changes before knowing how to encode it, and struggle to trace how local edits propagate. We present Plotscape, an authoring environment whose Unified Narrative Representation links narrative text and branch intent to variable writes and conditions. Authors can defer numerical values, inspect cross-path reachability after edits, and collaborate with an LLM grounded in that structure. In a within-subjects study (N=12) against a feature-ablated baseline, participants reported lower workload. Qualitative analysis also showed three limits. Reachability feedback did not replace narrative judgment, deferred values were sometimes forgotten, and delegation eroded authors' understanding.

\end{abstract}

\ccsdesc[500]{Human-centered computing~Interactive systems and tools}

\keywords{Branching Narrative Authoring, Creativity Support Tools, Human-AI Collaboration, Narrative Visualization}
\begin{teaserfigure}
  \includegraphics[width=\textwidth]{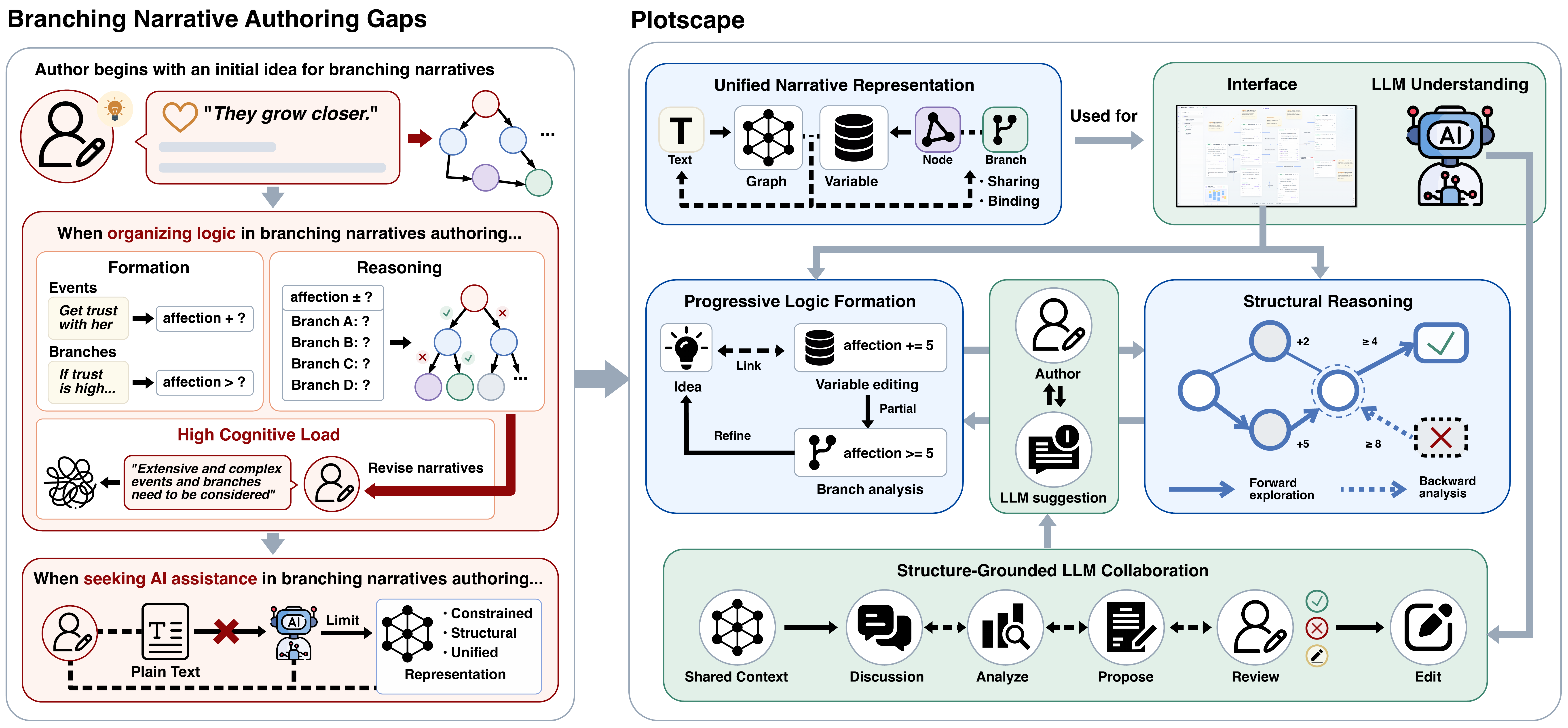}
\caption{\label{fig:teaser}
We designed a structure-centered authoring approach and implemented a system, Plotscape, to assist authors in forming and reasoning about branching narrative logic through a Unified Narrative Representation (UNR) that links narrative content to its logic in one structure. This representation supports progressive logic formation, cross-path structural reasoning, and structure-grounded LLM collaboration.}
\Description{A two-panel figure. The left panel, "Branching Narrative Authoring Gaps," shows an author expanding an initial idea into a branching structure, then facing high cognitive load when organizing events, branches, and variables, and limited help from plain-text AI. A gray arrow leads to the right panel, "Plotscape," which centers on a Unified Narrative Representation linking text, graph, variables, nodes, and branches. It grounds an LLM interface and supports progressive logic formation, structural reasoning (forward exploration and backward analysis), and a structure-grounded author–LLM collaboration loop: shared context, discussion, analyze, propose, review, and edit.}
  \label{fig:teaser}
\end{teaserfigure}

\authorsaddresses{}
\maketitle

\section{Introduction}
Branching narratives, common in visual novels and story-driven games, let reader or player choices shape how a story unfolds~\cite{interactivenarratives,carstensdottir2019player}. A choice can change what happens next and what becomes possible much later. Saving a character early may bring them back to help the player, opening a path that would otherwise stay closed. To make such consequences persist, authors encode them in the story's logic through state variables and branch conditions.

As a branching narrative grows, this logic becomes hard to form and hard to keep consistent~\cite{jones2023authorial,spierling2009authoringissues}. Authors often settle what an event should change before they know exactly how to encode it, a pattern that research on incremental formalization has described in other domains~\cite{shipman1994incrementalformalization,shipman1999formalityharmful} and that our formative study confirms for branching narratives. A local edit to a variable write or a branch condition can quietly change which downstream scenes and endings remain reachable~\cite{jones2023authorial,veloso2021validating}. The question we address is how authoring tools can help authors form narrative logic while a story is still taking shape, see its effects across paths without reconstructing them mentally, and draw on AI assistance without giving up their own decisions.

Existing tools address parts of this problem. Twine, Yarn Spinner, Ink, and articy:draft let authors express choices, variables, and conditions~\cite{twine,yarnspinner,ink,articydraft}, and game engines and studio toolkits support implementing and debugging that logic in a running game~\cite{unitymanual,unrealblueprints,larian2024bg3toolkit}. Verification tools analyze reachability and continuity once the logic has been written~\cite{veloso2021validating,dendryscope}. AI-assisted systems support ideation, generation, and, increasingly, structured story graphs with conditional transitions~\cite{yuan2022wordcraft,talebrush,whatelse,wu2026orchidcreator}. 
These systems provide important support for structured authoring, verification, or AI-assisted generation, but they less directly support the progressive translation of evolving narrative intent into logic while using the same author-confirmed structure for cross-path analysis and AI assistance. 
Deciding how an evolving intention should become a variable or condition, and checking what that decision does to the rest of the story, therefore remains substantially with the author.

To ground our design, we conducted a formative study with seven creators experienced in branching-narrative authoring. Four findings shaped the approach, concerning when logic takes shape, why it becomes hard to maintain, and where authors want AI to help. Authors formed logic progressively, often deciding what an event changes well before assigning variables and values. As narratives expanded, they lost track of how states created in one path were reused in conditions elsewhere, and revising one part of the logic meant reworking others. They welcomed AI help with this logical bookkeeping while wanting narrative and logical decisions to remain their own.

We developed \textit{Plotscape}, a structure-centered authoring environment, in response to these findings. Its Unified Narrative Representation (UNR) links selected narrative text spans to the variable writes they motivate and pairs each branch's natural-language intent with its conditions. Narrative and logic therefore stay in one structure that authors edit and the system analyzes. On this representation, Plotscape lets authors commit to the direction of a change while deferring its value, recomputes cross-path reachability after each confirmed edit and traces why a branch is or is not reachable, and grounds an LLM assistant in the same author-confirmed structure and analysis results. The central idea is to separate narrative commitment from numerical commitment and to give structural analysis and the LLM a single source of truth, so that feedback and suggestions remain traceable to what the author has decided.

We evaluated Plotscape in a within-subjects study with 12 creators against a feature-ablated baseline that kept the editing interface and an LLM assistant but removed the structural mechanisms. Participants reported lower workload with Plotscape, and most completed logic formation faster. The qualitative analysis also showed where this support ends. Some participants forgot deferred values until the end of the task, some read the absence of unreachability warnings as evidence that the logic was complete, and one participant who delegated extensively to the assistant could no longer understand the logic when they needed to take over.

This paper makes three contributions to HCI research on creativity support and human-AI collaboration.

\begin{enumerate}[label=(\arabic*), leftmargin=*]
\item \textbf{Formative findings on how experienced creators form branching-narrative logic}, in particular that narrative commitment precedes numerical commitment and that cross-path dependencies are a major source of maintenance effort.
\item \textbf{Plotscape and its Unified Narrative Representation}, which demonstrate how deferred numerical specification, reachability feedback during formation, and structure-grounded LLM assistance can be built on one representation that keeps logic traceable to narrative intent.
\item \textbf{Empirical findings on how authors use structure-centered support, and three design implications for tools that assist logic formation with AI.} Deferred values should be resolved together once later structure can inform them, unchanged reachability must not be mistaken for unchanged narrative consequences, and AI proposals must separate what the shared structure determines from what remains the author's choice.
\end{enumerate}

\section{Related Work}

\subsection{Authorial Burden and Progressive Formalization in Interactive Narrative}

The burden of authoring interactive narratives comes from producing more content and from coordinating states and consequences across different paths~\cite{jones2023authorial}. Authors must maintain narrative text and dynamic rules, often using separate tables and diagrams whose synchronization adds work~\cite{spierling2009authoringissues}. The Cognitive Dimensions framework provides a lens for these difficulties: hidden dependencies concern relationships that are difficult to discover, while viscosity concerns the effort required to make changes~\cite{green1996cognitivedimensions}. Logic expression must also accommodate the gradual clarification of creative intent. Research on incremental formalization advocates allowing information to begin in less formal forms and become explicit through interaction~\cite{shipman1994incrementalformalization,shipman1999formalityharmful}. For branching narrative authoring, this suggests allowing authors to decide what an event changes before fixing the variables, writes, and conditions that encode its consequences. This does not require delaying every decision; it allows different parts of the logic to become precise at different stages. These perspectives motivate support for both the progressive specification of logic and the inspection of dependencies as narratives evolve.

\subsection{Narrative Authoring Tools and Representational Approaches}

Tools such as Twine, Ink, and articy:draft support authoring branches and their associated logic~\cite{twine,ink,articydraft}. Such tools make branches, scripts, and logical expressions available for browsing and revision within a structured authoring workflow. Creation Kit, the Baldur's Gate 3 Toolkit, and The Witcher 3 REDkit connect game-content editing to their respective runtime environments~\cite{bethesda2023creationkit,larian2024bg3toolkit,cdpr2024redkit}. These production environments also coordinate narrative logic with quests, objects, and runtime behaviors. In these tools, variables and conditions are script embedded in passage text or attached to nodes, and a passage's prose gives no indication of which of its events a given write is meant to encode. Plotscape instead links each variable write to the narrative span that motivates it and pairs each branch condition with a natural-language statement of the branch's intent, so that narrative and logic can be inspected together, analyzed structurally, and read by an LLM as one structure. Its intended role is to support this authoring work before downstream game implementation, and compatibility with production workflows remains a separate requirement.

Alternative representations organize narrative development around different authoring objects. Storylets use recombinable content modules with prerequisites and selection mechanisms~\cite{sketchingamapofstoryletsdesignspace}, while quality-based narrative uses state to govern content availability~\cite{short2016beyondbranching}. Versu develops narratives through interactions among characters and social practices~\cite{evans2014versu}. Planning-based methods organize development through formal goals and rules~\cite{riedl2010narrative,young2013plans}; StoryAssembler explores dynamic choice-driven generation, while graphical story-world interfaces investigate how to make formal mechanisms more accessible~\cite{storyassembler,poulakos2016storyworld}. These representations offer different ways to distribute authoring work between specifying individual developments and maintaining the modules, states, or rules that govern them. 

\subsection{Structural Analysis and Verification for Narrative Authoring}

Prior work supports structural inspection and exploration of narrative possibilities. WhatIF combines network visualization, storyline-difference views, and custom metrics to support the planning and prototyping of branching narratives~\cite{mishra2025whatif}. WhatELSE uses adjustable abstraction levels to help authors compare and reshape envisioned stories and variants~\cite{whatelse}. Elsewise organizes playthroughs along author-configurable narrative dimensions to support exploration of open-ended possibility spaces~\cite{wang2026elsewise}. Together, these systems make relationships among possible developments available for inspection and revision, extending authoring beyond the content of individual scenes.

Computational analysis complements these views by checking states, conditions, and paths. DendryScope supports queries about non-local reachability in quality-based narratives and provides visualizations for exploring possible playtraces~\cite{dendryscope}. Story Validator allows authors to test assumptions and narrative properties to detect inconsistencies and understand outcomes across playthroughs~\cite{veloso2021validating}. Recent work also checks story continuity using graphs derived from production metadata and provides counterexample traces to locate problems~\cite{paduraru2026storycontinuity}. These systems analyze properties of already encoded narrative states and rules. Plotscape builds on the same analytical foundations but differs in when analysis runs and who consumes its results. Reachability is recomputed each time an author confirms a write or condition, including while numerical values are still pending, and the results are exposed both to the author on the canvas and to the LLM assistant. Its structural reasoning concerns paths and states under author-confirmed logic, and it does not establish whether that logic adequately expresses narrative intent.

\subsection{AI-Supported Narrative Authoring and Authorial Control}

LLM-supported systems embed generation within structured authoring workflows. Drama Llama combines storylet orchestration with LLMs to provide authorable responsiveness~\cite{sun2025dramallamallmpoweredstorylets}, while Dramamancer uses LLM-driven storylets to produce executable interactive narratives~\cite{dramamancer2025}. Orchid organizes narrative elements and LLM behavior through staged authoring scaffolds~\cite{orchid}. Orchid-Creator uses story graphs, cards, and global variables to define scenes and conditional transitions, with playtesting supporting revision~\cite{wu2026orchidcreator}. These systems establish structured scenes, conditional transitions, and storylet orchestration as foundations for LLM-supported narrative authoring. These systems primarily ground language generation in narrative text, authored cards, or conversational context. Plotscape's focus is the progressive formation and maintenance of logic during authoring. Narrative text and branch intent remain linked to editable variable writes and conditions, and the same structural analysis that informs the author also grounds the assistant's explanations and revision proposals. The question is how this support helps authors turn evolving intentions into explicit logic and continue revising it as cross-path dependencies accumulate.

Mixed-initiative research emphasizes joint refinement, user control, and clarification when intent is uncertain~\cite{horvitz1999mixedinitiative}, with suggestion, evaluation, modification, and selection forming a continuing creative process~\cite{deterding2017mixedinitiative}. Authorship Drift further shows that self-efficacy and trust evolve during LLM-assisted writing, and that self-efficacy trajectories are associated with authorship of the final text~\cite{park2026authorshipdrift}. These findings motivate attention to how authors judge suggestions and retain authority over evolving artifacts. In Plotscape, AI proposals are grounded in narrative logic and structural analysis, and changes require author review and confirmation. Authors must still judge whether a suggested variable write or condition captures the intended narrative consequence, a choice that structure alone cannot settle. This workflow provides opportunities for author judgment without assuming that approval alone ensures continued understanding. We therefore examine how authors progressively form logic, maintain cross-path relationships, and work with AI while developing branching narratives.
\section{Formative Study}

To understand how creators develop and maintain the underlying logic of branching narratives, we conducted a formative study focused on how authors coordinate narrative content with state and conditional logic, maintain these relationships across paths, and use AI-based authoring support. We combined a task-based think-aloud activity with semi-structured interviews and analyzed the resulting observational and interview data thematically to inform our system design.

\subsection{Participants}

We recruited seven adults through social media, each with two to five or more years of experience creating branching narratives. Their experience included narrative design, story planning, scriptwriting, and independent game development across interactive narratives, visual novels, and games with multiple paths or endings. Their workflows commonly involved documents, spreadsheets, mind maps, Twine, and articy:draft. Our sample primarily reflected branching-narrative authoring and early-stage structural planning rather than downstream game production or engineering. We refer to the formative-study interviewees as I1--I7. The study was approved by our institution's ethics committee. All participants provided informed consent and received US\$15 for their participation.

\subsection{Procedure}

Participants first described their roles, project experience, and commonly used tools, and then spent approximately 20--30 minutes developing a branching game narrative using their familiar workflows while thinking aloud. The task focused on how they formed an initial structure, expanded branches, organized content, and specified the conditions and consequences of narrative choices.

We then conducted an approximately 30-minute semi-structured interview covering how participants organized branches, represented choice conditions and consequences, maintained dependencies when narratives changed, perceived limitations of existing tools, and used or envisioned visual representations and AI-based authoring support.

\subsection{Data Analysis}

Two researchers independently conducted open coding on the observation notes and verbatim interview transcripts, focusing on branching-narrative authoring, logic formation and maintenance, existing tools, and AI-based support. They compared codes, resolved disagreements through discussion and reference to the original data, developed a shared codebook, and clustered related codes into themes while also examining contradictory evidence. This process resulted in four interrelated findings.

\subsection{Findings}

\begin{itemize}[leftmargin=*]
\item \textbf{F1: Branching narrative authoring involves both story content and the logic that supports narrative development.} Participants described how earlier choices continue to shape later developments through supporting logic. I2, for example, described a dialogue choice that changed another character's attitude toward the protagonist and used a numerical ``affinity'' variable to carry this consequence forward and determine later responses. I3 similarly configured variables and conditions during authoring before moving content into the game engine.

\item \textbf{F2: Narrative decisions can precede precise logic, which gradually takes shape during authoring.} Participants sometimes decided how the narrative should change before determining the variables and conditions needed to represent that change. I5 first outlined chapters and themes, then developed story content, and only later considered detailed behaviors and logic. I2 similarly annotated relevant conditions while writing in Word and deferred implementation until configuring path transitions in Excel: ``I might not think about the specific implementation until I have finished writing the whole story---for example, whether I need to create a new variable to record this event.'' As the logic became more concrete, I2 sometimes returned to earlier content to add dialogue, choices, or state updates.

\item \textbf{F3: Cross-path dependencies complicate logic maintenance as narratives expand.} As branching structures expanded, participants described how states created by earlier choices could be reused in later scenes and conditions, creating dependencies across paths. I1 noted, ``Whenever I modify branching content, I have to repeatedly rewrite and reorganize the logic, and the process becomes quite messy.'' I2 found textual transitions harder to follow as branches increased and used flowcharts to understand relationships across paths, while I5 wanted to identify all nodes affecting the same trust value and related downstream content.

\item \textbf{F4: Authors value AI assistance with logic while retaining decision authority.} Participants wanted AI to help reason through and organize logical details while remaining in control of story creation. I5 hoped that AI could ``help me sort out the logic,'' but emphasized, ``I still want the most basic ideas to come from myself.'' I7 regularly provided current text, documents, or images to AI tools to obtain context-relevant responses, although transferring this context across systems required additional effort. Participants also judged whether AI suggestions aligned with their narrative intentions. As I2 explained, ``Sometimes its ideas are not necessarily right. But when you talk with AI, it helps you clarify what your own ideas actually are.'' Participants therefore viewed AI as useful for reasoning and exploration while retaining authority over narrative and logical decisions.
\end{itemize}

\subsection{Design Goals}

After completing the thematic analysis, the two researchers conducted a design synthesis workshop with two practitioners who had relevant branching-narrative authoring experience and had not participated in the formative study. During the workshop, we discussed the de-identified codes, theme summaries, and representative examples from the formative study, focusing on the design tensions reflected in F1--F4 and the corresponding authoring needs. Drawing on these discussions, the research team synthesized four design goals. F1 characterizes the authoring work itself and underlies DG1, and F2 to F4 identify the difficulties that DG2 to DG4 address.

\begin{itemize}[leftmargin=*]
    \item \textbf{DG1. Keep narrative and logic within the same authoring context. (F1)}
    The system should keep narrative content, branching structure, and supporting logic connected so that authors can inspect and revise them together.
    \item \textbf{DG2. Support the progressive specification of logic. (F2)}
    The system should allow authors to express narrative changes before all logical details are known and progressively specify, revise, or remove variable writes and branch conditions as the narrative develops.
    \item \textbf{DG3. Support global understanding and maintenance of logic across paths. (F3)}
    The system should help authors understand how states propagate across narrative paths, inspect which story developments are supported by the existing logic, and assess how local narrative or logical changes affect other paths and downstream content.
    \item \textbf{DG4. Support structure-aware and author-controlled AI collaboration. (F4)}
    The system should enable AI to provide relevant suggestions, explanations, and revision options grounded in the evolving narrative structure and logic, while allowing authors to inspect, revise, accept, or reject these outputs and retain final control over narrative and logic decisions.
\end{itemize}

\section{System Design}

\subsection{System Overview and Architecture}

\begin{figure}[tb]
    \centering
    \includegraphics[width=\columnwidth]{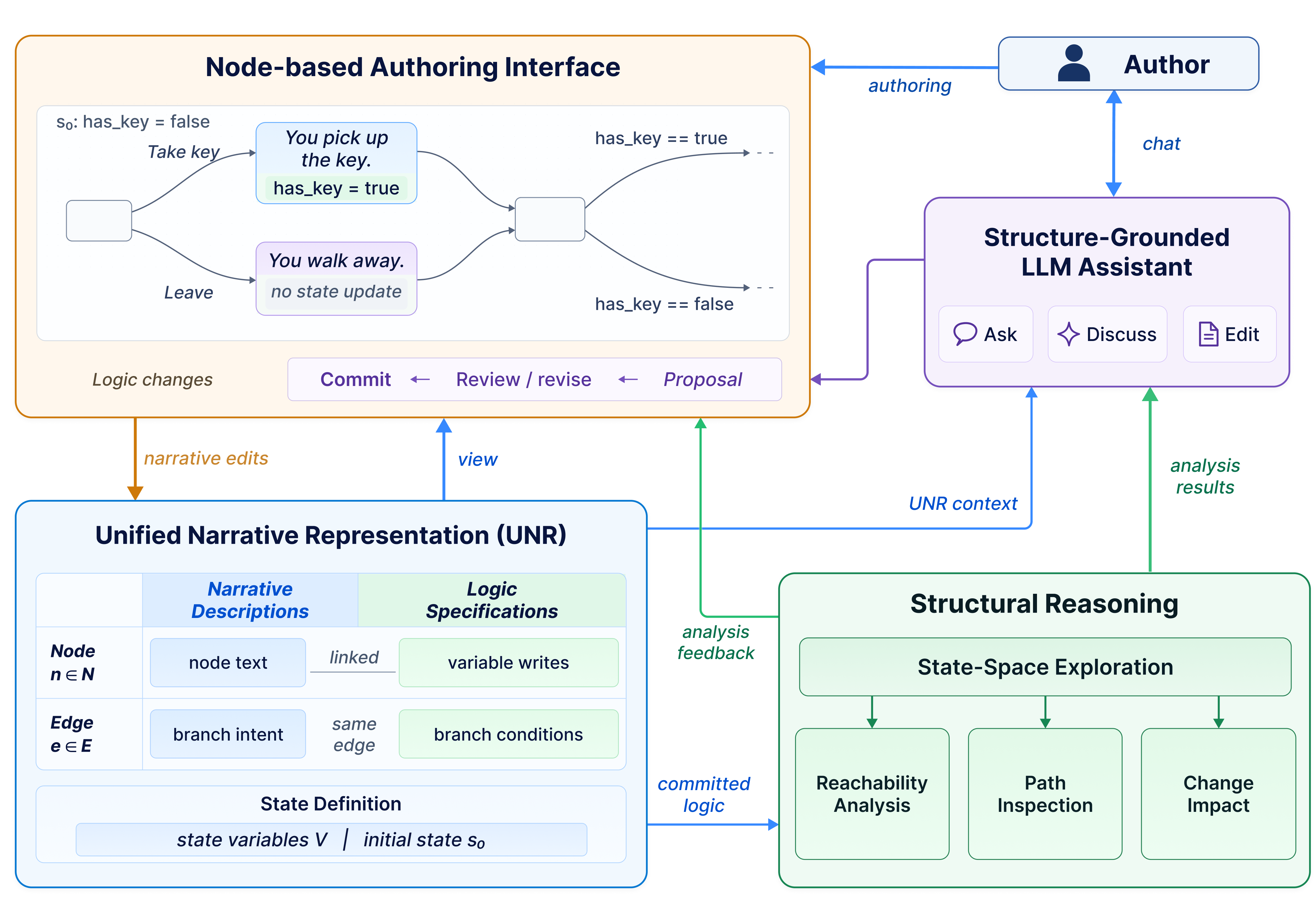}
    \caption{Plotscape's system architecture. The node-based authoring interface, structural reasoning, and LLM collaboration are organized around a shared Unified Narrative Representation (UNR). Author-confirmed edits update the UNR, structural reasoning informs authoring and LLM collaboration, and assistant-proposed changes remain subject to author review and confirmation.}
    \Description{A system-architecture diagram organized around a central Unified Narrative Representation (UNR). The UNR is a table linking narrative descriptions (node text, branch intent) with logic specifications (variable writes, branch conditions), plus a state definition. Arrows connect it to a node-based authoring interface (top left, showing a small branching example with a has_key variable), a structural-reasoning module (right, with reachability analysis, path inspection, and change impact), and a structure-grounded LLM assistant (top right). The author edits via the interface; confirmed edits update the UNR, structural results inform authoring and the assistant, and assistant proposals return for author review.}
    \label{fig:arch}
\end{figure}

Plotscape is a structure-centered authoring environment that supports the progressive formation and maintenance of branching narrative logic (Figure~\ref{fig:arch}). It operationalizes our four design goals through a shared representation and three authoring capabilities. To keep narrative content, branching structure, and supporting logic within the same authoring context (DG1), Plotscape is built around a Unified Narrative Representation (UNR) that links node text to variable writes and branch intent to branch conditions in one structure. On top of this shared representation, the system supports progressive logic formation (DG2), cross-path structural reasoning (DG3), and structure-grounded LLM collaboration under author control (DG4).

Authors develop narrative content and branches through a node-based interface while progressively specifying their associated logic. Once logical elements are confirmed by the author, Plotscape performs cross-path structural reasoning to expose state propagation, reachability, and the downstream effects of revisions. The same author-confirmed UNR and its structural reasoning results ground LLM-based suggestions, explanations, and revision proposals, so that the assistant and the analysis work from a single source of truth, and authors retain final authority over changes to the narrative and its logic.

\subsection{Unified Narrative Representation (DG1)}

To keep narrative content, branching structure, and supporting logic connected within the same authoring context (DG1), Plotscape uses a Unified Narrative Representation (UNR) as its underlying data model. The UNR integrates \textbf{narrative descriptions} and \textbf{logic specifications} within a shared directed-graph representation. Narrative descriptions consist of \textbf{node text} and \textbf{branch intent}, describing what happens at a narrative node and how the story is intended to continue along a branch. Logic specifications consist of \textbf{variable writes} on nodes and \textbf{branch conditions} on branches, describing how narrative events update story state and what conditions must hold for a branch to be available.

Formally, the executable narrative is represented by a directed graph $G=(N,E)$, a set of state variables $V$, and an author-specified initial state $s_0$, where $N$ and $E$ denote the sets of atomic narrative nodes and directed edges, respectively. Each atomic node $n \in N$ contains node text and zero or more variable writes, while each directed edge $e \in E$ represents a possible narrative branch and contains its associated branch intent and branch conditions. State variables record information that persists across the narrative and may affect later branching decisions. For example, a Boolean variable \texttt{has\_key} can record whether the player has obtained a key, while a numerical variable \texttt{affection} can represent a character's affinity toward another character.
During execution, the system starts from the initial node and state $s_0$. When an atomic node is reached, its variable writes update the current state. The system then evaluates the conditions on outgoing edges against the updated state, and branches whose conditions are satisfied become available. Variable writes therefore determine how narrative states evolve, while branch conditions determine how those states affect subsequent paths.

\subsection{Progressive Logic Formation (DG2)}

\begin{figure}[tb]
    \centering
    \includegraphics[width=\columnwidth]{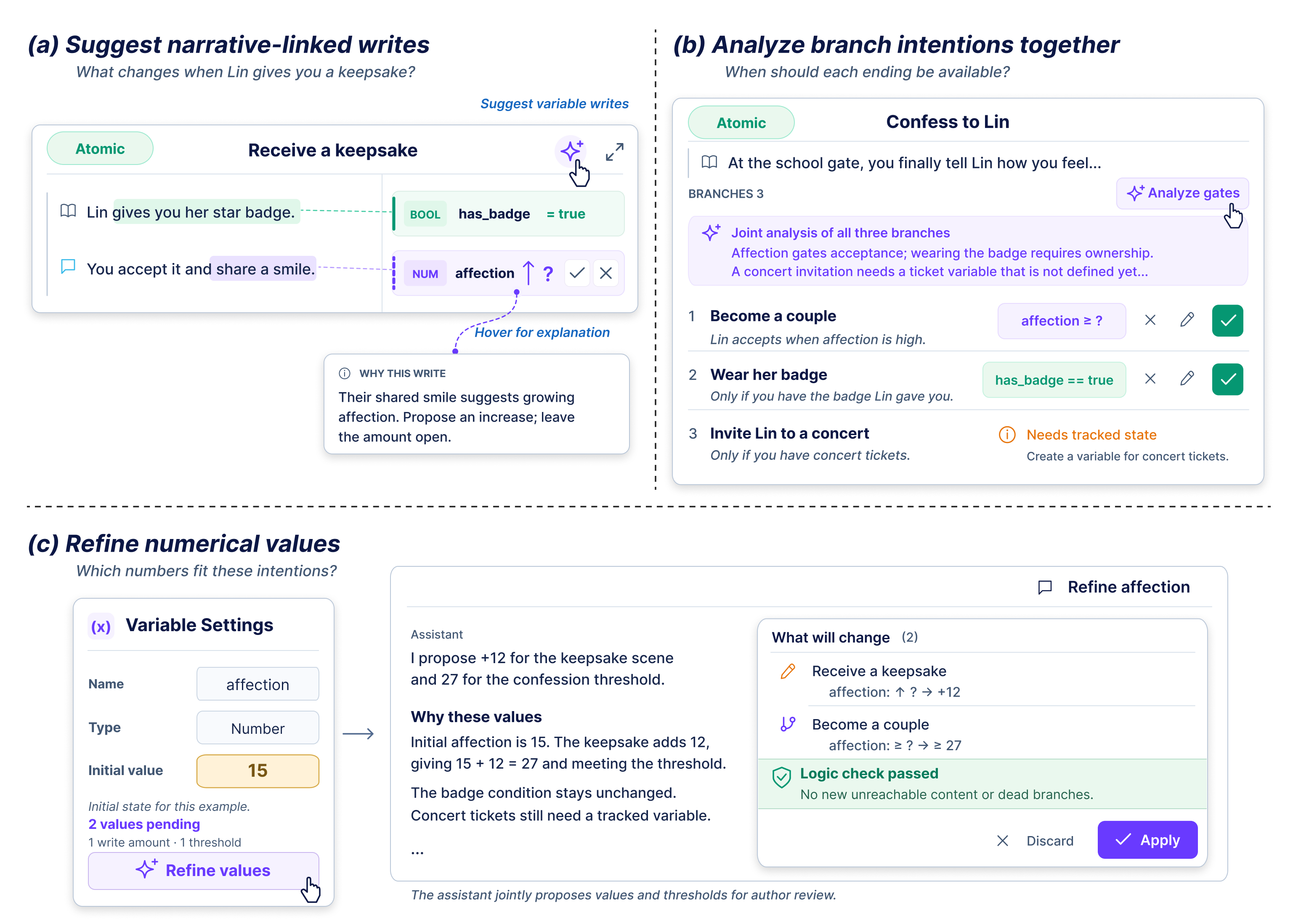}
    \caption{Progressive logic formation in Plotscape. (a) Authors manually select narrative spans and associate them with variable writes; AI suggestions support this process and provide explanations on hover. Solid and dashed markers indicate confirmed writes and pending suggestions, respectively. (b) The system jointly analyzes outgoing branch intents to suggest conditions and identify requirements needing additional state variables. (c) Deferred numerical specification leaves values and thresholds unspecified, shown as question marks. Refine values packages the relevant requirements for the assistant, which analyzes them and returns recommendations and a change proposal. Candidate edits must pass logic checks before proposal presentation and require author confirmation before application.}
    \Description{A three-part figure on progressive logic formation. Panel (a) shows an atomic node where the author selects narrative spans and links them to variable writes (has_badge, affection), with AI suggestions and hover explanations, and solid versus dashed markers for confirmed versus pending writes. Panel (b) shows joint analysis of three outgoing branch intents, proposing conditions and flagging a branch that needs a new tracked variable. Panel (c) shows deferred numerical specification: a variable-settings card with pending values, a "Refine values" action, and an assistant proposal presenting recommended increments and thresholds, a rationale, and a passed logic check for author review.}
    \label{fig:logic_formation}
\end{figure}

Narrative decisions can emerge before the precise logic needed to represent them is fully specified (F2). To support progressive logic specification (DG2), Plotscape allows authors to develop logic incrementally from evolving narrative descriptions rather than requiring variables, writes, and conditions to be fixed in advance. Node text provides the narrative context for defining variable writes, while branch intent provides the basis for specifying branch conditions. Because these mappings are not uniquely determined by narrative descriptions alone, authors remain responsible for deciding how narrative intentions should be represented in logic. Figure~\ref{fig:logic_formation} illustrates the corresponding logic-formation workflow.

\subsubsection{Progressively Specifying Logic through Narrative Descriptions}

Plotscape embeds this logic formation process directly in the node-based authoring environment. For node-level logic, authors can select specific spans of node text and associate them with variable writes, explicitly linking narrative events to corresponding state changes (Figure~\ref{fig:logic_formation}(a)). The system preserves these relationships so that each variable write remains traceable to its narrative source. When related text changes, Plotscape can identify the associated variable writes and prompt authors to examine whether the existing logic remains appropriate.

For branches, branch intent and branch conditions are represented together on the same directed edge (Figure~\ref{fig:logic_formation}(b)). Authors can therefore inspect and revise the conditions governing a branch while editing its narrative intent, without maintaining a separate mapping between narrative descriptions and logical configuration.

Plotscape also provides task-specific LLM assistance during this process. For nodes, the system uses the current node text, surrounding narrative context, and existing variables to propose candidate variables and variable writes. For branches, it considers outgoing branch intents together to propose candidate branch conditions. These outputs are presented as editable suggestions rather than applied directly; authors decide whether to revise, accept, or incorporate them into the UNR.

\subsubsection{Deferred Numerical Specification}

Numerical logic may require more structural context before exact values can be determined. Authors may already know which variable an event affects and in which direction it changes, while leaving the precise value unresolved. For example, a story event may clearly increase a character's affinity without yet determining whether the corresponding write should be $+1$ or $+2$. Similarly, an author may know that a branch depends on a numerical variable before deciding its exact threshold. These values often depend on other writes to the same variable, related branch conditions, and how the variable develops across different narrative paths. Plotscape therefore separates narrative commitment, the decision that an event changes a variable in a given direction, from numerical commitment, the decision of by how much.

Plotscape therefore allows authors to defer specific numerical values while preserving the narrative judgment that has already been made (Figure~\ref{fig:logic_formation}(c)). For node-level writes, authors can first specify the affected variable and direction of change without assigning an exact value. For branch conditions, they can specify the relevant numerical variable and comparison relationship while leaving the threshold unresolved. As related writes and conditions accumulate, authors can inspect how the same variable is used across nodes and paths and progressively refine these values.

The LLM can further analyze related variable writes, branch conditions, and surrounding narrative context to propose candidate values and thresholds. These proposals remain editable and are incorporated into the UNR only after author confirmation. In this way, Plotscape preserves narrative-level certainty while allowing numerical logic to become more precise as additional structural context becomes available.

\subsection{Cross-Path Structural Reasoning (DG3)}

\begin{figure}[tb]
    \centering
  \includegraphics[width=\columnwidth]{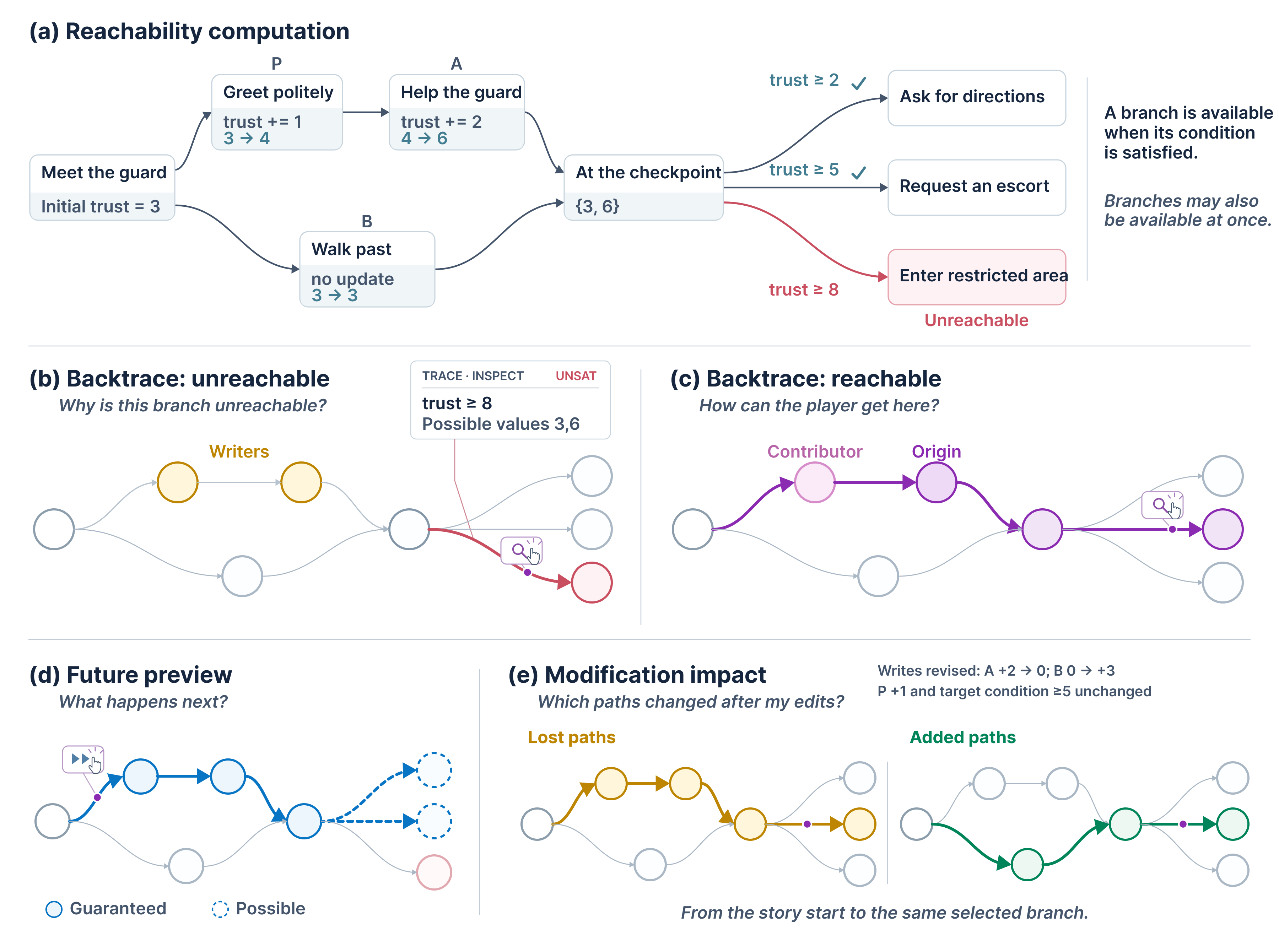}
  \caption{Structural reasoning over author-confirmed logic, illustrated with a shared narrative example. (a) State propagation determines reachability, with unreachable content marked red. (b) Backtracing an unreachable branch reveals relevant variable writes and possible value ranges that explain the unmet condition. (c) Backtracing a reachable branch identifies supporting writes (Contributor) and the write that establishes condition satisfaction (Origin). (d) Future preview distinguishes downstream content reachable from all possible states in which the selected branch can be taken (Guaranteed) from content reachable from only some of these states (Possible). (e) Modification impact compares feasible routes from the story entry through the same selected branch between the last reviewed version and the current version. Yellow marks routes that are no longer feasible, and green marks newly feasible routes. The selected branch may remain reachable in both versions.}
  \Description{A figure illustrating structural reasoning over author-confirmed logic on a shared narrative example. Panel (a) shows forward reachability computation across nodes (guard trust variable), with an unreachable branch marked red. Panel (b) backtraces an unreachable branch, highlighting relevant writers and possible value ranges that explain the unmet condition. Panel (c) backtraces a reachable branch, marking supporting writes (Contributor) and the establishing write (Origin). Panel (d) future preview distinguishes content reachable from all possible entering states of the selected branch (Guaranteed) from content reachable from only some (Possible). Panel (e) Modification impact compares feasible routes from the story entry through the same selected branch between the last reviewed version and the current version. Yellow marks routes that are no longer feasible, and green marks newly feasible routes. The selected branch may remain reachable in both versions.}
  \label{fig:structural_reasoning}
\end{figure}

As branching narratives expand, author-confirmed variable writes and branch conditions can create dependencies that span multiple scenes and paths, making their consequences difficult to track locally (F3). To support global understanding and maintenance of branching logic (DG3), Plotscape performs cross-path structural reasoning over the author-confirmed logic represented in the UNR. Figure~\ref{fig:structural_reasoning} provides an overview of these reasoning operations.

The system propagates narrative state forward from the entry node and initial state. For each node $n$, it maintains the possible incoming states $S_n$ produced by preceding paths. For each state $s \in S_n$, Plotscape applies the variable writes at $n$, evaluates the conditions of outgoing branches under the updated state, and propagates reachable states to successor nodes. Because the same node may be reached through different paths, the analysis preserves multiple possible states associated with that node. Based on these results, Plotscape identifies currently reachable and unreachable nodes and branches and exposes this information on the canvas (Figure~\ref{fig:structural_reasoning}(a)). Unreachability is reported only when state exploration completes.

Authors can inspect structural relationships around a selected branch. For an unreachable branch, Plotscape presents the values reached by relevant variables and identifies requirements that remain unsatisfied (Figure~\ref{fig:structural_reasoning}(b)). For a reachable branch, it reveals preceding paths and relevant state changes that contribute to satisfying its conditions (Figure~\ref{fig:structural_reasoning}(c)). Authors can also inspect downstream reachability from a selected branch. The future preview distinguishes downstream content reachable from all possible states in which the selected branch can be taken (Guaranteed) from content reachable from only some of these states (Possible; Figure~\ref{fig:structural_reasoning}(d)). These categories describe reachability across states; players still choose which available paths to follow.

Cross-path reasoning also supports revision and maintenance. When an author modifies a variable write or branch condition, Plotscape compares the current analysis with the version the author last marked as reviewed. For a selected branch, the modification-impact view shows routes from the story entry through that branch that have become feasible or ceased to be feasible. These changes can occur even when the branch remains reachable in both versions. Authors can inspect the changed routes to judge whether the revised logic matches their narrative intentions (Figure~\ref{fig:structural_reasoning}(e)). Marking the changes as reviewed updates the reference version for subsequent comparisons. In this way, Plotscape externalizes cross-path dependencies that would otherwise need to be tracked mentally during revision.

\subsection{Structure-Grounded LLM Collaboration (DG4)}

Participants valued AI assistance for reasoning through logic while wanting it to remain grounded in the evolving narrative and under their control (F4). To support structure-aware and author-controlled AI collaboration (DG4), Plotscape grounds its LLM assistant in the author-confirmed narrative and logical structure represented by the UNR, which gives the assistant and the structural reasoning a single source of truth. The assistant can access relevant nodes, branches, state variables, variable writes, branch conditions, and structural reasoning results, allowing its responses to draw on the current narrative--logic structure rather than relying only on conversational context.

Authors interact with the assistant through natural-language queries and editing requests. They can ask why a branch is reachable or unreachable, which preceding states support a path, or what downstream content may be affected by a modification. They can also request changes to nodes, branches, variable writes, or branch conditions. For editing requests, the assistant examines the current UNR and relevant structural reasoning results and presents the resulting changes as proposals for author review. Authors can inspect, revise, accept, or reject these proposals; only author-confirmed modifications are written back to the UNR and trigger updated structural analysis.

The same structure-grounded LLM infrastructure supports the task-specific assistance used during progressive logic formation, including suggestions for variables, variable writes, branch conditions, and numerical values or thresholds. These dedicated interactions support specific logic-formation tasks, while the conversational assistant enables more open-ended examination and modification of the broader narrative structure. Across both forms of interaction, LLM outputs remain proposals, while final narrative and logical decisions remain with the author.

\subsection{Prototype}

We implemented Plotscape as an interactive prototype that brings narrative authoring, structural reasoning, and LLM assistance into a shared workspace.

\subsubsection{Implementation Details}
Plotscape is implemented as a web-based application with a React frontend and a custom backend harness written in TypeScript. The node-based narrative canvas is built using React Flow\footnote{\url{https://reactflow.dev/learn}}. The UNR serves as the shared data model for narrative content, branching structure, and associated logic, supporting the authoring interface, structural reasoning, and LLM assistance. The backend coordinates structural reasoning and LLM assistance, with a custom orchestration layer managing tool calls and proposed edits. LLM assistance is powered by DeepSeek V4 through the DeepSeek API\footnote{\url{https://api-docs.deepseek.com/}}. The assistant uses tools to access narrative elements and structural reasoning results, and returns proposed edits for author review. Only author-confirmed edits are applied to the UNR.

\subsubsection{Interface}

\begin{figure*}[t]
    \centering
    \includegraphics[width=\textwidth]{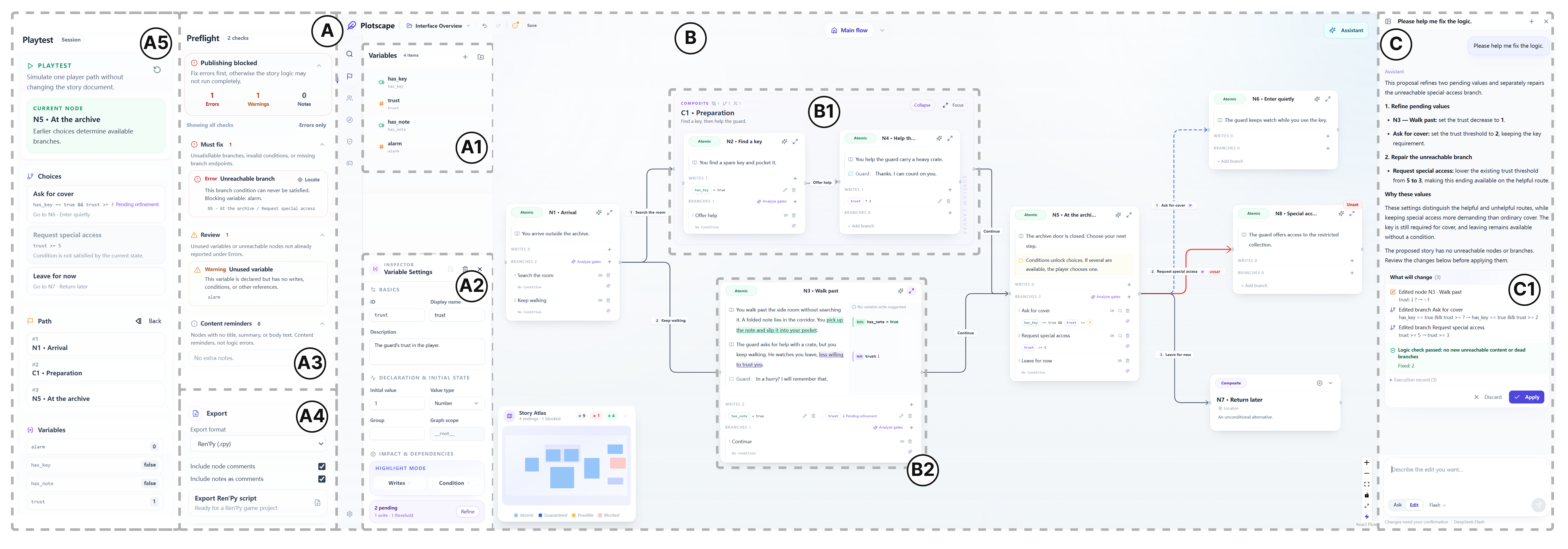}
    \caption{Plotscape's authoring interface.
    \textbf{(A) Sidebar:} The variable list (A1) and selected-variable details (A2) provide access to variable types, initial values, descriptions, dependency highlighting, and numerical refinement.
    The sidebar also provides views for structural checks (A3), story export (A4), and playtesting (A5).
    \textbf{(B) Narrative canvas:} A node-based flowchart organizes the branching story.
    Composite nodes (B1) encapsulate expandable subgraphs, while atomic nodes (B2) display narrative text and associated variable writes.
    Branch regions display branch intents and conditions.
    \textbf{(C) Assistant panel:} Authors can submit questions and editing requests to the structure-grounded LLM assistant.
    Proposal cards (C1) show before-and-after differences, structural check results, and review controls.
    Different interface states are shown side by side for illustration.}
    \Description{Overview of the Plotscape interface. The left side juxtaposes views for variable management, structural checks, export, and playtesting. The central canvas shows composite subgraphs, atomic nodes, and their branch connections. The right side shows the assistant conversation and a modification proposal outlined by a gray dashed border.}
    \Description{A screenshot of Plotscape's authoring interface with three regions. On the left, a sidebar (A) shows a variable list and selected-variable details (A1, A2), plus panels for structural checks (A3), export (A4), and playtesting (A5). In the center, a node-based narrative canvas (B) organizes the branching story, with composite nodes (B1) and atomic nodes (B2) showing narrative text and variable writes, and branch regions showing intents and conditions. On the right, a conversation panel (C) hosts the LLM assistant, with proposal cards (C1) displaying before-and-after differences, check results, and review controls.}
    \label{fig:interface-overview}
\end{figure*}

Plotscape's interface comprises a sidebar, a narrative canvas, and an assistant panel (Figure~\ref{fig:interface-overview}).

\noindent\textbf{Sidebar.}
The sidebar provides access to variables, structural checks, export, and playtesting. Authors can select a variable to inspect or edit its type, initial value, and description, highlight its dependencies on the canvas, and request refinement of pending numerical values. The structural-check view provides feedback on the current logic, while the export and playtesting views support preparing and testing the story.

\noindent\textbf{Narrative canvas.}
The central canvas presents the story as an editable node-based flowchart. Authors can create and arrange atomic nodes, connect branches, and group related scenes into expandable composite nodes. Within atomic nodes, they can edit narrative text, link selected text spans to variable writes, and request AI suggestions. Branch regions allow authors to edit narrative intents and conditions and request joint analysis of outgoing branches. Reachability indicators and branch-level controls provide access to backtracing, future preview, and modification-impact views. These views combine canvas highlighting with information cards to connect analysis results to the relevant narrative elements.

\noindent\textbf{Assistant panel.}
The assistant panel supports natural-language questions and editing requests. Authors can discuss the current narrative logic, examine explanations, and review proposed changes. Proposal cards display before-and-after differences, structural-check results, and controls for accepting or rejecting changes. Task-specific requests, such as numerical refinement, also present their rationale and proposed edits in this panel.

\subsection{Usage Scenario}

We illustrate Plotscape's authoring workflow through a usage scenario, showing how a writer develops narrative content, progressively specifies its logic, and inspects the effects of revisions across paths. Figure~\ref{fig:interface-overview} shows the overall workspace. 

Alice is an independent game writer developing a short interactive story about entering a castle archive. She wants early choices, such as finding a key and interacting with a guard, to influence later events. She first writes the opening and related scenes and organizes them into branching paths. She groups the preparation scenes within an expandable composite node, where she can continue developing the internal narrative (Figure~\ref{fig:interface-overview}(B1)). Initially, she defines only a numerical variable, \texttt{trust}, to record the guard's trust in the player.

When writing a scene in which the player ignores the guard's request, Alice knows that this action should reduce trust but has not decided by how much. She links the relevant narrative text to a decrease in \texttt{trust}, leaving the magnitude unspecified. For a scene in which the player finds and pockets a key, she requests AI suggestions. The system proposes a Boolean variable to track possession of the key, links the corresponding text to a variable write, and explains its rationale. Alice reviews and accepts the suggestion (Figure~\ref{fig:logic_formation}(a)), progressively establishing logic as she develops the narrative.

As the story takes shape, Alice specifies when each branch at the archive entrance should be available. She first describes her intentions in text: for example, obtaining assistance from the guard requires both the key and sufficient trust. She then requests a joint analysis of these branches to obtain condition suggestions (Figure~\ref{fig:logic_formation}(b)). Once the main variable writes and branch conditions involving \texttt{trust} are in place, she uses Refine to resolve the pending magnitudes and thresholds together. Drawing on the current narrative and its logical relationships, the assistant presents its rationale and proposed edits in the right-hand panel for her review and approval (Figure~\ref{fig:logic_formation}(c)).

Alice subsequently revises an ending's entry requirements to adjust its difficulty. The modification-impact view shows routes through that ending branch that have ceased to be feasible, while the system marks the now-unreachable branch in red (Figure~\ref{fig:structural_reasoning}(a, e)). To understand the issue, she backtraces the branch and inspects relevant preceding scenes and possible variable values. She finds that none of the possible states at this branch satisfies the revised entry requirements (Figure~\ref{fig:structural_reasoning}(b)). She reconsiders the entry requirements, adjusts the logic, and confirms that the ending is reachable again.

With an initial version complete, Alice further examines the player experience. She backtraces particular endings to understand which earlier choices and state changes enable players to reach them. She also previews earlier branches to inspect which subsequent paths become available or unavailable (Figure~\ref{fig:structural_reasoning}(c, d)). This feedback helps her assess whether the story's logic matches her intentions and provides shared context for discussing further revisions with the assistant. Finally, she reviews the structural checks (Figure~\ref{fig:interface-overview}(A3)), playtests the choices and narrative transitions (Figure~\ref{fig:interface-overview}(A5)), and exports the story for subsequent development and content integration (Figure~\ref{fig:interface-overview}(A4)).

\section{User Study}

To examine how Plotscape supports authors in forming and maintaining branching narrative logic and how the integrated workflow affects subjective workload, we conducted a within-subjects study comparing Plotscape with a baseline matched in basic editing capabilities.

Building on the formative findings and design goals, the study focused on two core authoring activities and one cross-cutting interaction dimension: progressive logic formation (F1--F2; DG1--DG2), cross-path logic maintenance (F3; DG3), and structure-grounded AI collaboration (F4; DG4). Because the UNR serves as the shared representational substrate underlying these capabilities, we evaluated the integrated authoring workflow rather than treating the UNR as an isolated feature.

The study was guided by the following research questions:

\textbf{RQ1: Logic Formation:}
How does Plotscape support authors in forming state variables, variable writes, and branch conditions based on an existing narrative structure, and how does this affect the burden of logic formation?

\textbf{RQ2: Logic Maintenance:}
How does Plotscape support authors in understanding, inspecting, and maintaining established branching logic structures and their cross-path relationships?

\textbf{RQ3: Structure-Grounded AI Collaboration:}
How does structure-grounded LLM support assist authors in forming and maintaining branching narrative logic while enabling them to retain control over narrative and logical decisions?

\subsection{Participants}

We recruited 12 participants with experience in branching narrative creation ($M = 2.3$ years, $SD = 1.3$, range = 1--5 years). Participants were recruited through social media. All participants had professional or practical backgrounds related to branching narrative design, including narrative design, story planning, script writing, and independent game development. Their prior projects included interactive narrative experiences, visual novels, and game narratives with multi-path or multi-ending structures. Participants' experience primarily involved narrative ideation, branch organization, and logic management during the authoring process, aligning with the branching narrative logic formation and maintenance tasks examined in our study. The study was approved by our institution's ethics committee, and participants received US\$15 for their participation.

\subsection{Study Design and Baseline}

We employed a within-subjects design comparing Plotscape with a baseline matched in basic editing capabilities. Each participant used both tools to complete a continuous branching narrative logic task, with tool order and story-material assignment counterbalanced. We prepared two story materials with different characters and narrative backgrounds but matched structural requirements, including comparable numbers of nodes, branch scales, state dependencies, and downstream impacts of narrative changes. A pilot study indicated that the two materials were comparable in task completion time, structural complexity, and logic maintenance demands.

To ensure a fair baseline comparison, we referred to common capabilities provided by existing interactive narrative authoring tools and constructed the baseline based on the underlying implementation of Plotscape. The baseline reused Plotscape's underlying story data model and basic editing components, with the logic-formation and structural-reasoning support disabled. The baseline provided the same node-based canvas and basic interaction mechanisms as Plotscape, supporting the creation and editing of narrative nodes and branches, definition of state variables, addition of variable writes, setting of branch conditions, and searching and browsing of the narrative structure. The baseline also provided an LLM assistant. The assistant received a textual serialization of the current node text, variable definitions, writes, branch intents, branch conditions, and branch destinations. It could provide suggestions but could neither query structural reasoning tools nor edit the story; authors had to apply any desired changes manually. Both conditions used the same underlying LLM model and generation settings; their assistants differed in the available context representation, structural reasoning access, and editing capabilities.

Compared with Plotscape, the baseline did not include the structured authoring and maintenance mechanisms investigated in this paper. Specifically, it did not provide the logic formation support described in Section 4.3, the structural reasoning and path analysis support described in Section 4.4, or the structure-grounded LLM collaboration described in Section 4.5. This feature-ablated design kept the two tools consistent in their basic editing interfaces and access to an LLM assistant, while concentrating the experimental differences on the structured authoring and reasoning mechanisms examined in this work. The baseline assistant used the same model and system prompt but had no tool access to the UNR or to structural reasoning results. The comparison therefore examines whether these mechanisms reduce the burden of forming, understanding, and maintaining branching narrative logic.

\subsection{Tasks and Materials}

The study task consisted of two phases, focusing respectively on logic formation within an existing narrative structure and logic maintenance after introducing new narrative changes. Each tool condition was paired with an independent branching-narrative story material, and participants completed both phases on the same story. Both phases were based on prepared narrative materials. Participants were asked to form and maintain the logic supporting narrative branches based on the existing story structure rather than creating a complete story from scratch.

In Phase 1: Logic Formation, participants received a prepared narrative structure that already contained narrative text, nodes, existing branches, and branch intents. Participants were required to progressively specify the state variables, variable writes, and branch conditions that supported narrative progression based on the existing story. They were asked to establish the underlying logic of the story and ensure that the predefined endings could be reached under the intended conditions.

Participants began Phase 2 from task-valid but participant-specific logic configurations derived from their Phase 1 work rather than from a single standardized configuration. This preserved the valid logic representation developed by each participant while ensuring that Phase 2 did not begin from unresolved Phase 1 errors.

In Phase 2: Narrative Evolution and Logic Maintenance, participants locally extended and modified the existing narrative structure based on new narrative requirements. The added content needed to be integrated into the existing narrative while preserving the predefined endings and overall path goals. The task required participants to add or modify relevant narrative nodes and branches, supplement or adjust variable writes and branch conditions, and re-examine how the new content affected existing paths, state changes, and logical relationships. The new narrative requirements specified where changes should occur but did not prescribe the specific logic implementation.

The two story materials were matched in terms of structural scale and task requirements. Each story contained approximately 15 nodes. Completing the task typically required participants to establish around five state variables, including one core numerical variable that persisted throughout the narrative, and handle approximately seven branch conditions. The two tasks were comparable in text volume, branch depth, state dependencies, and logic maintenance demands, while allowing participants to adopt different but valid logic representations.

\subsection{Procedure}

Before the study, participants completed an informed consent form and a background questionnaire. Each story material was provided to participants in advance, allowing them to familiarize themselves with the basic plot and character backgrounds. This reduced the additional effort required to understand the narrative context during the task. At the beginning of the session, the researcher introduced concepts and operations shared across both conditions, as well as condition-specific functions, and provided brief practice sessions to reduce the influence of system familiarity on study outcomes. The tutorials and practices did not involve the logical requirements or solutions of the formal task materials.

Tool order and story-material assignment were counterbalanced across participants. Each condition consisted of Phase 1: Logic Formation and Phase 2: Narrative Evolution and Logic Maintenance. Before proceeding to Phase 2, each participant's Phase 1 configuration was checked against the predefined task requirements. When corrections were needed, the researcher worked with the participant to revise the configuration until the Phase 1 requirements were satisfied. Time spent on this between-phase checking and correction was not included in the task time for either phase.

Participants performed think-aloud during the tasks to describe their thoughts while forming, inspecting, and maintaining narrative logic. The study sessions were screen- and audio/video-recorded, and task times for both phases were recorded.

After each tool condition, participants completed the NASA-TLX and a within-condition questionnaire to evaluate their experience with the tool, including aspects related to narrative-logic coordination, understanding and maintenance of existing logic, and support from the LLM assistant. After completing both conditions, participants filled out a between-condition comparison questionnaire and participated in a semi-structured interview. The interview focused on how Plotscape's workflow related to participants' existing authoring practices, including their adaptation experiences, changes in working approaches, and suggestions for improvement. All study data were stored securely, and identifying information was removed from transcripts and analysis materials.

\subsection{Measures and Analysis}

Task performance included task time and logical correctness for both phases. Task time for each phase was measured from the start of the task until the participant indicated that they had finished working on that phase. This self-determined endpoint was used only to determine task time and did not imply that the resulting configuration satisfied the task requirements. Logical correctness was evaluated separately against predefined task requirements by examining whether the resulting logic produced the specified path availability and ending reachability under the relevant story states. For Phase 2, we additionally examined whether the newly introduced narrative changes were integrated without violating the existing path and ending requirements. Different logic implementations were considered correct as long as they satisfied these predefined requirements.

Participant self-reports included the NASA-TLX and a within-condition questionnaire after each condition, as well as a between-condition comparison questionnaire after both conditions. Subjective workload was measured using a seven-point adaptation of NASA-TLX, with overall workload calculated as the unweighted mean of its six dimensions. Higher scores indicated greater workload or poorer self-rated performance. The questionnaires captured participants' experiences with narrative-logic coordination, understanding and maintaining existing logic, and support from the LLM assistant, while also enabling comparisons between the two tool conditions. We summarized and compared task performance, NASA-TLX scores, and questionnaire responses across the two conditions.

Task times were summarized using means and standard deviations, and logical correctness was reported as the number of participants whose final configurations satisfied the predefined task requirements. Task times, overall NASA-TLX scores, and within-condition questionnaire ratings were compared between conditions using two-sided Wilcoxon signed-rank tests. Holm correction was applied separately to two comparison families: the two task-time measures and overall workload (three comparisons), and the 15 within-condition questionnaire items. Questionnaire rating distributions were visualized using medians and interquartile ranges, and matched-pairs rank-biserial correlations ($r_{rb}$) were reported as effect sizes. All p-values reported in the text and figures are Holm-adjusted, and all differences were calculated as Plotscape minus baseline.

The qualitative analysis was based on think-aloud data collected during the tasks and the post-study semi-structured interviews, with screen recordings used to provide context for relevant interactions. The analysis focused on how participants formed and maintained narrative logic, handled cross-path effects, collaborated with the LLM assistant, and retained control over narrative and logical decisions during this collaboration. Two researchers independently coded the think-aloud and interview data using a predefined coding framework, resolved disagreements through discussion, and identified themes relevant to the research questions.

\section{Results}

\begin{figure}[tb]
    \centering
    \includegraphics[width=\linewidth]{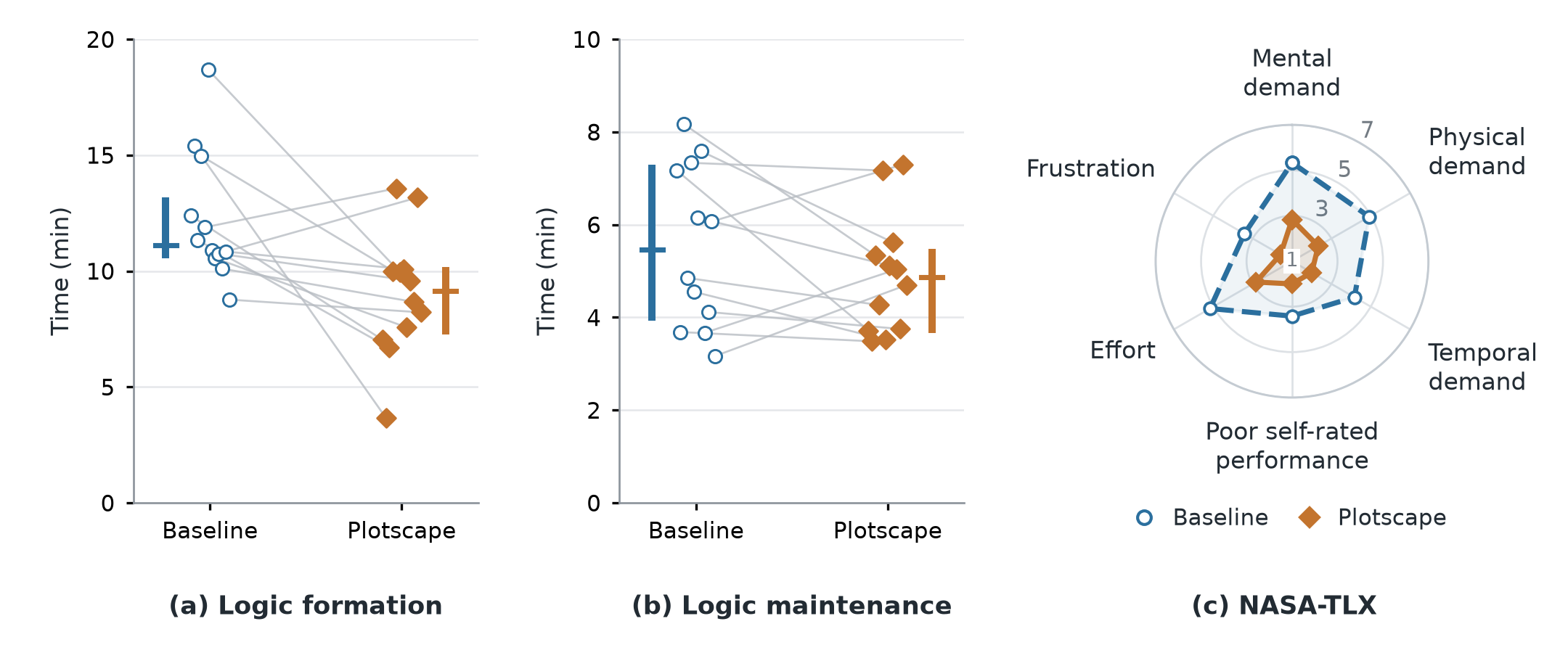}
    \caption{Task time and subjective workload. (a--b) Task times for the two phases: thin lines connect observations from the same participant; the thick vertical bars and horizontal ticks beside the observations indicate interquartile ranges and medians, respectively. (c) Mean scores for the six NASA-TLX dimensions. Each axis ranges from 1 to 7, with lower scores indicating lower workload or better self-rated performance.}
    \Description{A three-part results figure. Panels (a) and (b) are paired-dot plots of task time for the logic-formation and logic-maintenance phases, with thin lines connecting each participant's baseline and Plotscape observations and thick bars showing interquartile ranges and medians. Panel (c) is a radar chart comparing baseline and Plotscape across the six NASA-TLX dimensions (mental demand, physical demand, temporal demand, performance, effort, frustration), each axis from 1 to 7, where lower values indicate lower workload; Plotscape scores lie closer to the center.}
    \label{fig:results-task-workload}
\end{figure}

\noindent\textbf{Task performance.}
In Phase 1 (logic formation), mean task time was 9.02 minutes with Plotscape ($SD = 2.73$) and 12.21 minutes with the baseline ($SD = 2.79$), a descriptive difference of 3.20 minutes (approximately 26.2\%). 10 of the 12 participants were faster with Plotscape (Figure~\ref{fig:results-task-workload}a). The difference in Phase 1 task time did not reach statistical significance after Holm correction ($p = .054$, $r_{rb} = -.72$). The final configurations satisfied the predefined Phase 1 path and ending requirements for 11 of 12 participants with Plotscape and 9 of 12 with the baseline. In Phase 2 (logic maintenance), average task times were 4.92 minutes with Plotscape ($SD = 1.31$) and 5.54 minutes with the baseline ($SD = 1.75$; Figure~\ref{fig:results-task-workload}b). The difference in Phase 2 task time was also not statistically significant after Holm correction ($p = .258$, $r_{rb} = -.38$). In both conditions, the final configurations satisfied the predefined Phase 2 maintenance requirements for 11 of 12 participants.

\noindent\textbf{Subjective workload.}
Participants reported significantly lower overall NASA-TLX workload with Plotscape ($M = 2.26$, $SD = 0.56$) than with the baseline ($M = 4.40$, $SD = 1.17$; Holm-adjusted $p = .003$, $r_{rb} = -1.00$).

\begin{figure}[tb]
    \centering
    \includegraphics[width=0.95\linewidth]{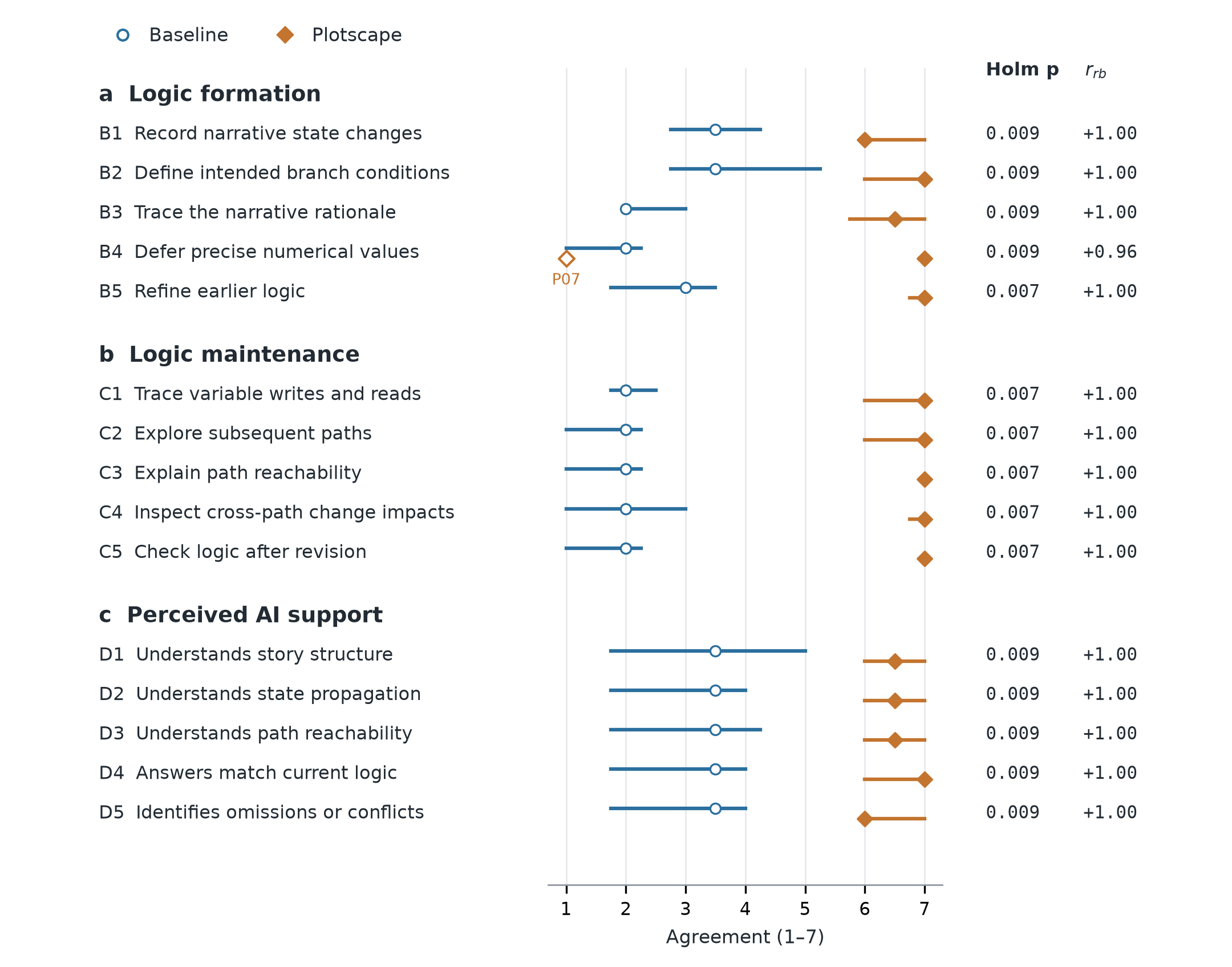}
    \caption{Within-condition support ratings for (a) logic formation, (b) logic maintenance, and (c) perceived AI support. Each item includes 12 paired responses. Points indicate medians, and horizontal lines indicate interquartile ranges. Ratings range from 1 to 7, with higher scores indicating greater perceived support. Condition colors and point shapes follow Figure~\ref{fig:results-task-workload}. The hollow orange diamond for B4 separately marks P07's rating of 1. Adjusted $p$-values and paired rank-biserial correlations are reported on the right.}
    \Description{A forest-style plot of within-condition support ratings grouped into three sections: logic formation (items B1–B5), logic maintenance (items C1–C5), and perceived AI support (items D1–D5). Each item shows paired baseline and Plotscape points as medians with interquartile-range lines on a 1–7 agreement scale, with Plotscape consistently rated higher. A hollow orange diamond separately marks participant P07's rating of 1 on B4. Adjusted p-values and paired rank-biserial correlations are listed on the right.}
    \label{fig:results-support-ratings}
\end{figure}

\noindent\textbf{Within-condition support ratings.}
Plotscape received higher mean ratings on all 15 items covering logic formation, logic maintenance, and perceived AI support, with all paired comparisons reaching statistical significance (Figure~\ref{fig:results-support-ratings}). For deferred numerical specification (B4), the mean rating increased from 2.08 with the baseline ($SD = 1.08$) to 6.42 with Plotscape ($SD = 1.73$). P07 rated Plotscape 1, below their baseline rating of 4, whereas the other 11 participants rated Plotscape 6 or 7. Mean ratings across the five logic maintenance items ranged from 6.42 to 7.00 for Plotscape and from 2.00 to 2.33 for the baseline; all 12 participants gave Plotscape a higher rating on each item. Mean ratings across the five AI support items ranged from 6.08 to 6.67 and from 3.08 to 3.33, respectively. These items reflect perceived support and are reported individually rather than combined into a composite scale.

\noindent\textbf{Overall preference.}
The mean rating on the bipolar seven-point comparison of overall support was 6.58 ($SD = 0.79$), where 4 indicated no clear difference and 7 indicated that Plotscape was substantially better. All 12 participants rated Plotscape above the midpoint, and all selected it for use in future projects.

\subsection{RQ1: Progressively Forming Logic from Narrative Descriptions}
\label{sec:results-logic-formation}

Participants frequently used contextual AI controls to configure variable writes and branch conditions. Nine of the 12 participants used node-level suggestions. P03 appreciated the targeted control of having the AI act ``exactly where I point,'' while P01 valued the reduction in manual configuration. Participants also checked, supplemented, or modified the suggestions. Some participants reported that the suggestions omitted conditions they had expected the AI to infer from the existing content. After specifying a relevant condition, P05 remained disappointed: the system ``should have been able to give a reasonably good answer by then, but it still couldn't.''

Participants accustomed to developing plots and branch logic together viewed Plotscape as reducing the need to continuously track state changes and path consistency. Seven of the 12 participants explicitly described a reduction in this tracking burden. Reflecting on their writing process, P10 recalled having to consider the story, variables, and numerical values simultaneously; P09 described needing to remember ``what each path corresponds to.'' When discussing using Plotscape in their own creative work, P09 anticipated that it would ``save a lot of effort.'' P08 felt they could ``think less about consistency between what comes before and after'' and ``focus more on creating the plot first.'' P02 attributed this to the fact that ``later adjustments would be much easier.''

Deferred numerical specification allowed participants to establish the direction of change before specifying exact values. Nine of the 12 participants used this mechanism, and four described it as smooth, convenient, or particularly memorable. With the baseline, participants either entered provisional values and revised them later (7/12) or calculated variable changes and thresholds along paths step by step (5/12); both approaches required concrete values during configuration. P05 explained that even if AI could supply the values later, they still had to ``put in an approximate default value first,'' which left them ``a little torn.'' Subsequent calibration required participants to revisit unresolved items. After using question-mark placeholders, P03 and P05 only remembered that values remained uncalibrated during their final checks before ending the task. P10 felt that the calibrated values were too close to the thresholds required to satisfy conditions, describing them as ``too close to the limit.'' They increased the increments and wanted control over how permissive or restrictive the proposed configuration would be. P07 did not use the deferred numerical specification mechanism and rated the corresponding questionnaire item 1. Throughout the task, P07 relied primarily on the conversational assistant for logic configuration rather than using the placeholder-based numerical workflow.

Compound conditions still required participants to express logical combinations explicitly. Eight of the 12 participants mentioned difficulties with parentheses, combining conditions, or enumerating cases without an \texttt{else} construct. P05 felt they still had to specify all possibilities and their prerequisites. P12 asked how to combine conditions using \texttt{and}, while P01 noted that users without programming experience would struggle to write complex conditions.

\subsection{RQ2: Reachability Feedback Guides Cross-Path Inspection but Does Not Replace Narrative Judgment}
\label{sec:results-logic-maintenance}

In the baseline condition, participants had to remember, calculate, and repeatedly check variable changes across paths. Five of the 12 participants accumulated configured variable changes along paths and checked them against ending thresholds. P02 remarked, ``Our story is relatively short; if it became longer, I don't think I could reason through it clearly.'' When completing the questionnaire, P07 also felt that people were not well suited to remembering numerical changes step by step. Although the baseline provided LLM support, participants expressed dissatisfaction with its performance. After a round of edits in the first baseline task, P03 said, ``This shows that the baseline isn't very good---it doesn't help me find the problems.'' Reflecting on their overall baseline experience in the interview, they added, ``I kept talking to this AI, but it kept lying to me.''

Unreachability indicators on the Plotscape canvas helped participants quickly locate branches requiring inspection. P03 and P06 used the indicators to inspect relevant configurations and trace state changes. In the interview, P05 noted that the system could ``immediately show me that this outcome is unreachable.'' Without such indicators, they would ``keep feeling unsure'' and repeatedly check earlier configurations. Through backward tracing, P06 found that the existing numerical configuration prevented trust from reaching 15 regardless of the choices made, and adjusted the values accordingly. P03 and P05 also identified and corrected problems through backward tracing.

P07 noted that some edits did not produce noticeable changes in the canvas-level reachability indicators even though the underlying logical relationships had changed, stating that ``these changes have not yet been captured by the system.'' When deciding whether the task was complete, some participants explicitly treated the absence of unreachable nodes as evidence that the current configuration was finished (P01, P02).

\subsection{RQ3: Structure-Grounded AI Supports a Spectrum from Local Assistance to Task Delegation}
\label{sec:results-ai-collaboration}

Participants differed in their preferred scope of AI assistance: some valued cross-node operations, while others emphasized local control. P09 preferred the assistant in the right-hand panel, which could handle a broader range of content, noting that the node-level controls ``would struggle in many situations.'' P03 preferred to keep edits local, as broader operations could leave them with ``less of a sense of control,'' whereas node-level suggestions acted ``exactly where I point.'' P12 wanted to define the scope by selecting a group of nodes and directing AI to focus on that content.

Participants retained judgment over logic configurations by reviewing, modifying, or rejecting AI suggestions. Seven of the 12 participants read or assessed suggestions before accepting them. After noticing omissions, P10 accepted the existing suggestions, invoked AI again, and made manual additions. P05 rejected a suggestion and rewrote the configuration independently. P09 first wrote a branch condition, then invoked branch-condition analysis to obtain AI suggestions for the remaining branches. After applying suggestions, five of the 12 participants continued checking the configurations on the canvas. Review was not consistent, however: in the calibration segment examined, P11 applied the results directly without reading the suggestions or checking further.

Sustained reliance on AI with limited review could make later manual takeover difficult. P07 relied primarily on the conversational assistant from Phase 1 onward, reviewing some suggestions early in the process but less frequently as the configuration became more complex. In Phase 2, P07 continued to rely heavily on the assistant. When manual intervention later became necessary, they reported difficulty reconstructing the variables and logic accumulated through the preceding AI-assisted edits: ``I don't know what variables I designed,'' and ``I had no idea what its logic was.'' This episode highlights a difficulty in taking over an evolving logic structure after sustained delegation.

Several participants wanted to direct the story themselves while AI helped implement the logic, although this division of work varied with their creative goals. P03 compared AI to a ``little secretary'' that should ``not interfere with the direction of my plot,'' but instead help manage variables and constraints. P10 described AI as ``scaffolding,'' and P11 wanted to determine the plot and flow while AI supplied details such as numerical values and key items. Author-led work could also involve proposing an idea and delegating its implementation: P09 and P10 wanted to describe their ideas verbally and have AI translate them into nodes, branches, and conditions. P12 noted that when independent developers prioritize gameplay and do not want to invest substantial effort in writing, ``AI might take the lead instead.''

A shared basis for participants' evaluations of AI was whether it could understand the existing narrative structure and use it to analyze and configure logic. Based on its handling of the current logic, P09 felt that AI ``did indeed understand the whole story.'' P10 summarized their requirement as ``just help me calculate these things correctly,'' while P11 valued its ability to ``write data based on a flowchart like this.'' Despite their different wording, these evaluations focused on whether AI could use existing nodes, variables, and conditions to support the current logic configuration.
\section{Discussion}

Our findings show how Plotscape's integrated support shaped three aspects of branching-narrative logic work: progressively forming logic from narrative descriptions, inspecting cross-path consequences during revision, and collaborating with AI over the same narrative--logic structure. At the same time, each form of support introduced or exposed a corresponding boundary: deferred decisions needed to be revisited, structural feedback needed to be interpreted within the scope of what it checked, and AI-mediated edits could become difficult to take over when authors lost track of accumulated logic. We discuss these tensions below.

\subsection{Deferred Numerical Specification: Leaving Decisions Open and Supporting Their Resolution}

Plotscape's deferred numerical specification can be understood through the lens of deferred commitment, which acknowledges that creative intentions can develop during authoring. Sch\"on describes design as a reflective conversation with situational materials, in which designers develop their intentions through seeing--moving--seeing, observation, and evaluation~\cite{schon1992reflectiveconversation}. Green likewise argues that notations should distinguish different degrees of definiteness~\cite{green1989cognitivedimensions}. In branching narratives, deciding that a character's trust should increase need not coincide with deciding how much it should increase. Plotscape's placeholders explicitly preserve unresolved decisions, preventing provisional values from appearing settled. This also resonates with recent concerns about premature convergence in creativity support tools~\cite{cao2025compositional}.

Leaving decisions open also requires support for their subsequent resolution. Shipman and McCall advocate allowing users to express information informally and supporting gradual formalization through candidate representations~\cite{shipman1994incrementalformalization}. Shipman and Marshall further argue that formalization costs can be distributed across stages, with system suggestions available for acceptance, modification, rejection, or deferral~\cite{shipman1999formalityharmful}. Plotscape applies this approach to numerical variable writes and branch thresholds: as structural information becomes more complete, the LLM proposes joint calibration schemes for authors to review and adjust. Because resolving one item often depends on decisions at other nodes and branches, this support needs to bring distributed decisions together and help authors understand the logic they jointly establish.

However, leaving decisions open may also change how authors attend to unresolved work. Green and Petre highlight trade-offs among cognitive dimensions, where improvements along one dimension may introduce difficulties along another~\cite{green1996cognitivedimensions}. Although Plotscape marks unresolved logic with dashed lines, P03 and P05 only remembered to return to numerical calibration when preparing to finish or move to a subsequent phase (Section~\ref{sec:results-logic-formation}). One possible explanation is that deferring numerical decisions allowed authors to shift their attention to other aspects of the narrative, but also made it easier to forget to return to calibration. Visible indicators do not necessarily keep unresolved work within authors' attention. How to help authors set decisions aside and resume judgment when needed remains an open design question.

Taken together, our discussion suggests that deferred commitment is particularly useful when values remain unresolved and later content and constraints can inform judgment. Its value also has boundaries: when a narrative fact and its logical meaning are already clear, such as obtaining a key corresponding to \texttt{has\_key = true}, a placeholder may offer little additional benefit; waiting without gaining new information may only accumulate management costs; and automated completion that authors cannot evaluate may shift from preserving their judgment to replacing it.

\textbf{Implication: Deferred values should be resolved together once later structure can inform them.} Deferral paid off when increments and thresholds depended on writes and conditions elsewhere, and the joint calibration step let participants settle them at once. It offered little when a fact's logical meaning was already clear, and it introduced a new risk, since P03 and P05 returned to pending values only when about to finish. Tools should therefore surface pending decisions at natural transition points, such as before playtesting or export.

\subsection{From Structural Feedback to Narrative Judgment: Understanding the Scope of Automated Checks}
Structural reasoning turns cross-path consequences that authors would otherwise need to work through themselves into directly inspectable feedback. Green and Petre describe \emph{progressive evaluation} as the ability to obtain feedback and assess progress while an artifact is still incomplete~\cite{green1996cognitivedimensions}. Plotscape applies this principle to the formation and maintenance of branching narrative logic: after adjusting variable writes or conditions, authors can inspect which paths the current logic supports without relying entirely on memory and step-by-step calculation. P03 and P06 used unreachability indicators to locate relevant configurations and trace state changes, while P05 associated immediate feedback with less repeated checking (Section~\ref{sec:results-logic-maintenance}).

However, a clear computational result does not address everything an author needs to judge. Reachability analysis determines whether nodes or branches can be reached under the committed states and conditions; it does not guarantee that those conditions reflect the author's narrative intent. P01 and P02 treated the absence of unreachability indicators as sufficient evidence of task completion, whereas P07 noted that some edits changed downstream logical relationships without changing the indicators (Section~\ref{sec:results-logic-maintenance}). For example, an ending might initially require both obtaining evidence and gaining a character's trust, but require only the evidence after an edit. The ending remains reachable, yet its entry conditions have changed. Although the modification-impact view makes some otherwise hidden changes in path feasibility visible, authors must still judge whether those changes align with their narrative intent. Authors who take the absence of unreachability indicators to mean that the overall logic still meets their expectations may therefore interpret the result as establishing more than the check covers.

Research on external cognition and cognitive offloading offers a perspective on this extension. Scaife and Rogers use \emph{graphical constraining} to explain how graphical representations both present information and constrain the inferences people can draw from it~\cite{scaife1996externalcognition}. In our context, reachability indicators highlight particular logical consequences and may increase their weight in authors' overall judgments. Risko and Gilbert discuss how cognitive offloading affects task processing and relates to metacognitive judgments about one's abilities and external support, potentially involving overreliance on automated outputs~\cite{risko2016cognitiveoffloading}. From this perspective, participants' completion judgments suggest a risk: authors may define sufficient checking through system results without adequately distinguishing the properties the system can establish from those requiring their own judgment. Our observations do not establish that feedback necessarily causes attentional narrowing or miscalibrated trust.

Authoring tools should therefore help authors understand both the conclusions of a check and their scope. A system's silence may mean either ``this check found no problems'' or ``this type of problem falls outside the check's scope.'' If the interface does not distinguish these meanings, authors may interpret a limited guarantee as a comprehensive one. For Plotscape, this means helping authors understand what property each form of structural feedback establishes and recognize that unchanged canvas-level reachability indicators do not imply unchanged path-level or narrative consequences. How to communicate these boundaries without information overload, and whether such support improves authors' checking and decisions about when to stop, require investigation through targeted diagnostic tasks.

\textbf{Implication: Unchanged reachability must not be mistaken for unchanged narrative consequences.} Reachability establishes that a path exists, and an edit can change which paths exist or what they require without changing that verdict. After an edit, the tool should show what changed in entry conditions and contributing writes even when no node became unreachable, so that a check's silence is read as the limit of its scope rather than as approval.

\subsection{Negotiating Intent, Delegation, and Takeover in Structure-Grounded AI Collaboration}

How authors define AI's role shapes the work they wish to delegate and the judgments they retain. Several participants viewed AI as an assistant for numerical configuration, condition specification, and logic checking, while retaining authority over characters and story direction. Their preferred modes of collaboration nevertheless differed. P03 preferred targeted assistance at individual nodes, P07 wanted the agent to produce a draft for subsequent review, and P12 noted that the desired degree of AI involvement varied with the creative context (Section~\ref{sec:results-ai-collaboration}). These preferences echo Horvitz's emphasis on allowing users to invoke and terminate automated assistance~\cite{horvitz1999mixedinitiative}. In our setting, authors also need to choose where and how much to delegate as their creative goals change.

Participants expected AI to understand and implement their intentions, yet P09 found that a suggestion omitted an affection condition, and P05 was puzzled that an existing condition did not lead to an appropriate suggestion (Section~\ref{sec:results-logic-formation}). These accounts suggest that collaboration requires both authors' intentions and AI's interpretations to be made explicit. Authors need to communicate narrative goals, constraints, and key preferences not yet captured in the text or structure, without independently specifying every formal detail. AI, in turn, needs to explain how it translates these requirements into variables and conditions, which choices are grounded in existing information, and which remain assumptions requiring author confirmation. When the available content does not determine the author's choice, the model can propose a plausible implementation but cannot establish through inference alone that it is the intended one. Horvitz advocates dialogue to resolve key uncertainties about user intent while considering the cost of interruption~\cite{horvitz1999mixedinitiative}. In this context, authors can clarify their intentions by discussing candidate solutions, while the system should surface unresolved assumptions that affect logical choices, preventing guesses from being implicitly treated as author-approved decisions.

The verifiability of suggestions allows these judgments to focus on concrete logical choices. In proposing a variable write or branch condition, AI also chooses how to interpret narrative events, prerequisites, and consequences. Item-by-item checking of variables and conditions, along with P05's rejection of suggestions that did not meet their expectations, illustrates authors' scrutiny of these choices (Section~\ref{sec:results-ai-collaboration}). A verifiable suggestion should therefore provide more than an applicable configuration: it should connect its key assumptions to the relevant narrative content, variables, or branches. A shared representation supports these connections, allowing authors to identify omissions or inappropriate logical choices and request revisions. Authors can thus assess how AI translates their intentions into logic, rather than merely deciding whether to execute an operation.

After accepting suggestions, maintaining an understanding of the evolving artifact and continuing to work on it remain challenging. Having relied primarily on the agent for configuration, P07 needed to take over when the agent could no longer modify the structure, but reported difficulty continuing because they no longer understood the variables and logic already established (Section~\ref{sec:results-ai-collaboration}). This case suggests that approving individual suggestions does not necessarily provide an understanding of the overall structure accumulated through successive edits. It raises a research question: how can systems reduce authors' ongoing maintenance burden while preserving their ability to understand and continue working on their artifacts when collaboration breaks down?

\textbf{Implication: AI proposals must separate what the shared structure determines from what remains the author's choice.} Authors state the goals and constraints that the text does not already carry, and the assistant marks which parts of a proposal follow from existing structure and which are assumptions awaiting confirmation. Authors choose the scope of each request, from a single node to the whole story, and at any scope the logic that accumulates must remain legible enough for them to take over, as P07 could not.

\subsection{Limitations and Future Work} 

Jones~\cite{jones2023authorial} distinguishes the \textit{authoring wall}, where branching increases the volume of required content, from the \textit{complexity ceiling}, where managing multiple states and their downstream consequences makes content increasingly difficult to author. Plotscape primarily addresses the latter by supporting logic formation and maintenance. Composite nodes help authors organize content hierarchically, but do not eliminate state-space complexity. Usability and analysis performance at larger scales, as well as the representation's suitability for other narrative structures, require further evaluation.

Our baseline was a feature-ablated version of Plotscape, and participants could readily tell which condition lacked structural support. The consistent differences therefore indicate that the structural mechanisms reduced perceived burden relative to their absence. They do not rule out expectation effects, and they do not show superiority over authors' existing toolchains. Because the NASA-TLX was administered once per condition, the workload results also do not separate logic formation from maintenance. Although mean task times were lower with Plotscape in both phases, neither difference reached statistical significance after Holm correction. An advantage in task time therefore remains uncertain. Nevertheless, lower workload ratings, higher perceived-support ratings, and qualitative accounts of reduced tracking and checking effort together suggest a less burdensome authoring experience with Plotscape in the studied tasks. In addition, we did not systematically evaluate the quality of LLM suggestions or their failure modes beyond the cases reported in Section 6, and the prepared narratives meant that the progressive formation of logic alongside story writing, which DG2 targets, was only partly exercised.

Integration with downstream production workflows is also limited. Export support alone does not ensure that narrative logic is preserved across tools or readily integrated into game development. Further work is needed to assess compatibility with target environments and support revision after export and round-trip maintenance with game engines.

Our controlled study used prepared stories and separated logic formation from maintenance to facilitate comparison. In authors' own projects, plot development, logic specification, and revision may be more closely intertwined as intentions evolve. Short sessions cannot fully capture this process or reveal how authors manage unresolved decisions, adjust AI collaboration, and sustain their understanding over time.

Formal logic remains a barrier. Several participants reported difficulties with parentheses and AND/OR combinations in compound conditions. Although AI suggestions reduce manual configuration, authors must still understand these expressions to judge whether they reflect their narrative intent. This may impose additional learning demands, particularly when authors independently inspect, revise, or take over complex configurations.

Future work will examine larger narratives and improve analysis and interaction performance. We will refine the AI harness's context management, tool orchestration, and execution feedback to improve suggestion quality, responsiveness, and recovery from failures. We will also explore more accessible ways to specify and understand narrative logic, and investigate sustained use in authors' own projects alongside downstream tools.

\section{Conclusion}

This paper presents Plotscape, an authoring environment for forming and maintaining branching narrative logic as a story develops. Its central idea is to separate narrative commitment from numerical commitment and to give structural analysis and an LLM assistant a single author-confirmed structure to work from, so that feedback and suggestions remain traceable to what the author has decided. A within-subjects study with 12 creators showed lower workload than a feature-ablated baseline and characterized how authors used reachability feedback and structure-grounded suggestions to understand and revise their logic. It also showed where this support ends. Deferred decisions were sometimes forgotten, the silence of a structural check was sometimes read as completeness, and extensive delegation left one author unable to take over. Tools for branching narratives should therefore support the formation of logic as intentions evolve, and should make the scope of their checks and the assumptions of their suggestions visible so that authors can keep judging what the tool cannot.

\bibliographystyle{ACM-Reference-Format}
\bibliography{ref}

\clearpage

\end{document}